\documentclass[fleqn,usenatbib]{mnras}
\usepackage[T1]{fontenc}
\usepackage{graphicx}
\usepackage{xcolor}
\usepackage{amsmath}

\makeatletter\def\fps@figure{tp}\def\fps@table{tp}\def\fps@dblfloat{tp}\makeatother

\newcommand{\Euclid}{\textit{Euclid}} 
\newcommand{\RomanT}{\textit{Roman}}

\title[A first look at strong lenses with Roman]{A first look at galaxy-scale strong lenses with Roman}
\author[N. E. P. Lines]{Natalie E. P. Lines\thanks{E-mail: natalie.lines@port.ac.uk}
\\
Institute of Cosmology and Gravitation, University of Portsmouth, Dennis Sciama Building, Burnaby Rd, Portsmouth PO1 3FX, UK\\
}
\date{Accepted XXX. Received YYY; in original form ZZZ}
\pubyear{2026}

\begin{document}
\label{firstpage}
\pagerange{\pageref{firstpage}--\pageref{lastpage}}
\maketitle

\begin{abstract}
We present the first look at the population of galaxy-scale strong gravitational lenses discoverable with the \textit{Nancy Grace Roman Space Telescope}, using 31\,deg$^2$ of commissioning data.
Applying a machine-learning lens finder adapted from \Euclid\ to $1.3\times10^7$ cutouts, we identify 197 probable and 382 possible lenses.
The heterogeneous filter coverage and depth of these data allow us to measure how lens discovery depends on depth, wavelength, and colour.
The density of probable lenses increases by a factor of $2.2\pm0.2$ per magnitude of depth, reaching around 10\,deg$^{-2}$ at depths comparable to the Deep tier of the High-Latitude Wide-Area Survey.
At fixed depth, searches at different wavelengths recover similar lens densities but complementary lens populations, while colour information increases the number of probable lenses by approximately 40 per cent.
Searching the 11.3\,deg$^2$ of overlapping \Euclid\ imaging with the same approach, we find $1.5\pm0.2$ times as many probable lenses with \RomanT\ as with \Euclid.
\RomanT\ recovers most \Euclid\ lenses at comparable depths, whereas about a third of the \RomanT\ probable lenses are not candidates in \Euclid.
Lens modelling of the probable galaxy--galaxy lenses shows that those identified only by \RomanT\ have similar Einstein radii but redder background sources, by approximately 0.7\,mag in VIS$-$F146.
While future searches of more representative \RomanT\ data will provide a more complete lens census, this first sample provides a preview of what is to come and highlights the dependence of lens discovery on survey design and the potential of \RomanT's deep, high-resolution near-infrared imaging.
\end{abstract}

\begin{keywords}
gravitational lensing: strong -- methods: data analysis -- surveys
\end{keywords}

\section{Introduction}

\begin{figure*}
  \includegraphics[width=1\textwidth]{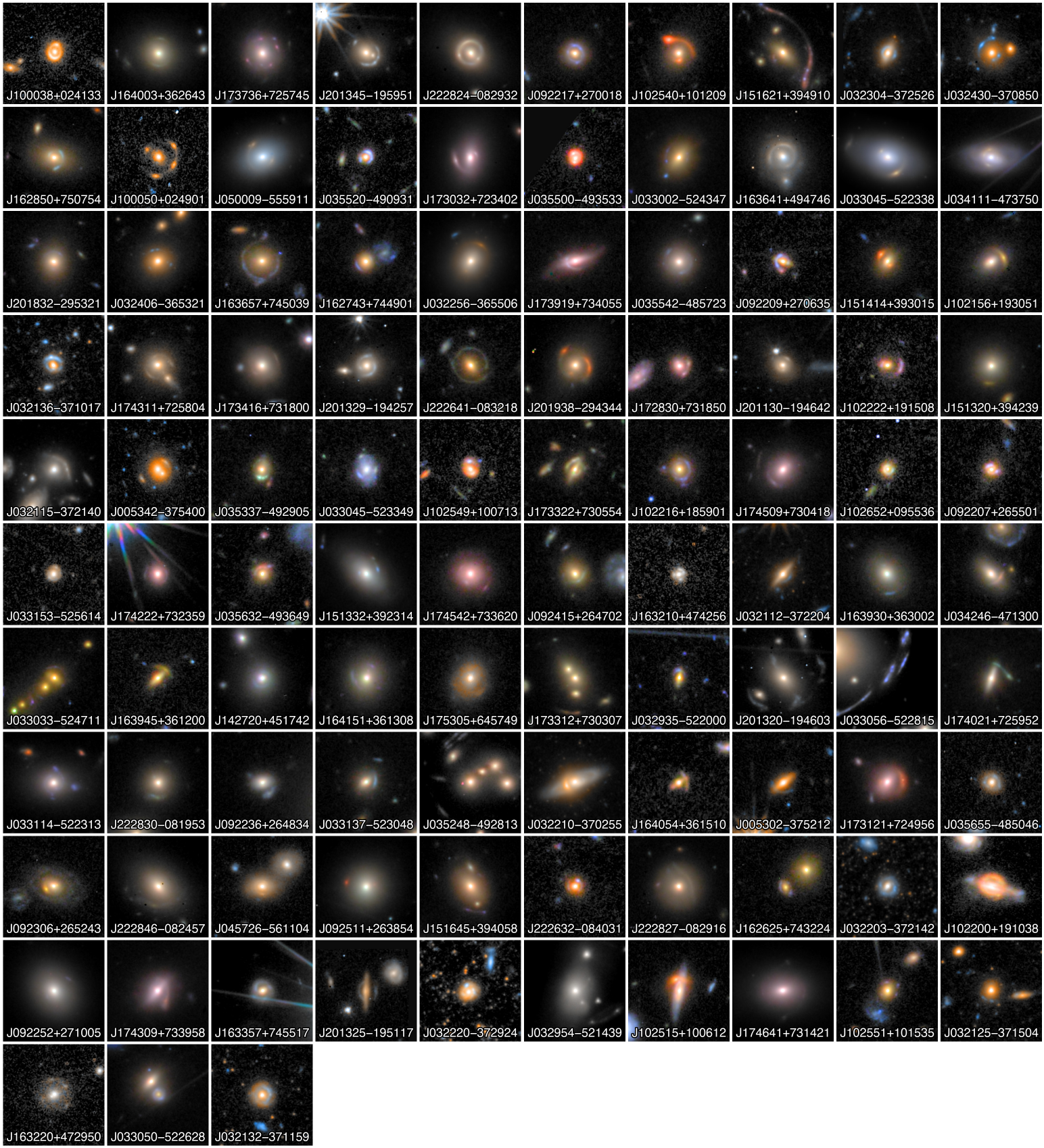}
  \caption{Colour images of the 103 probable \RomanT\ lenses imaged in more than one filter. Stamps are 10\,arcsec across with north up, east left.}
  \label{fig:gallery}
\end{figure*}

\begin{figure*}
  \includegraphics[width=1\textwidth]{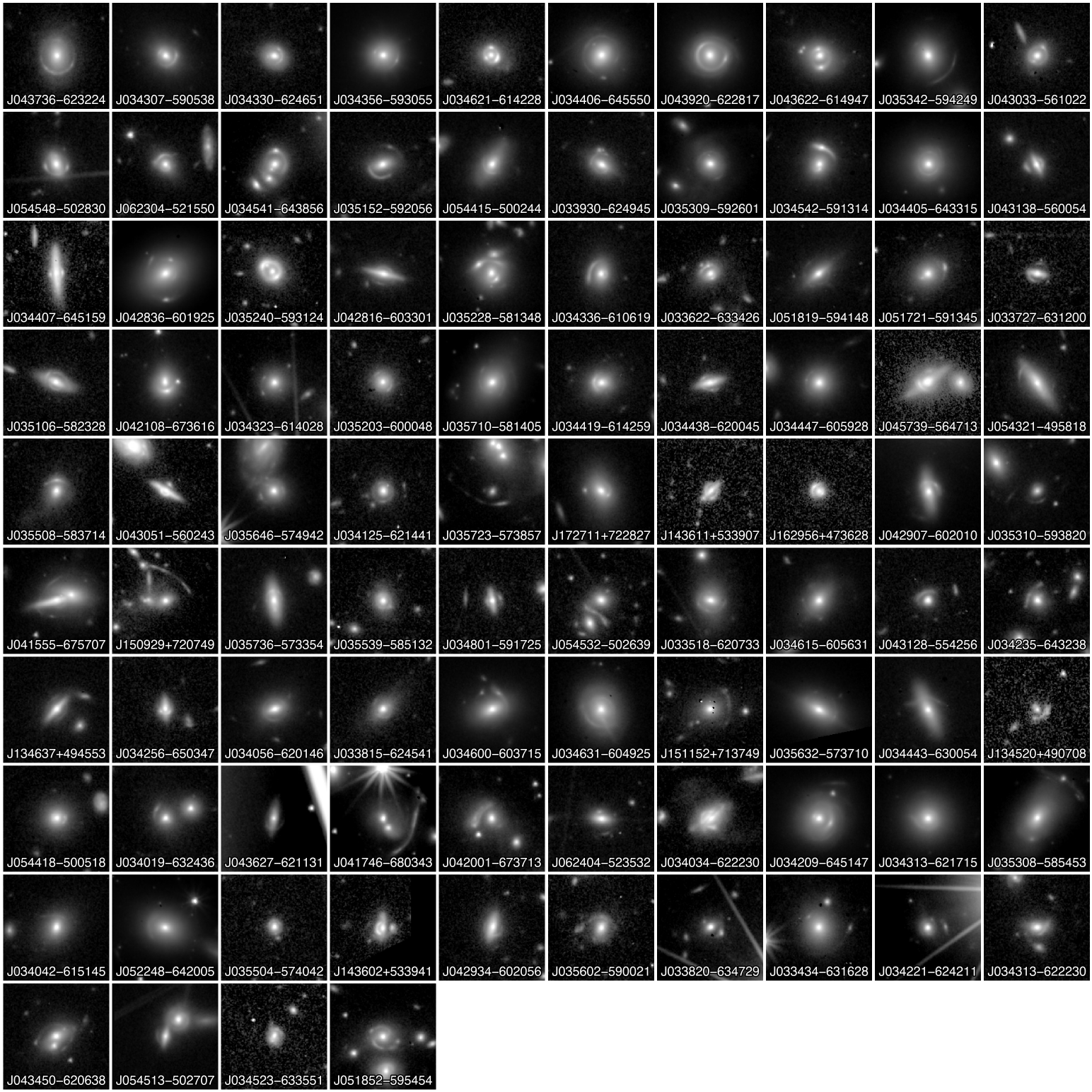}
  \caption{As Fig.~\ref{fig:gallery}, for the 94 probable \RomanT\ lenses imaged in a single filter.}
  \label{fig:gallery_grey}
\end{figure*}

Strong gravitational lenses measure the total mass and mass distribution of galaxies \citep{Auger2010b}, trace the evolution of galaxy structure with redshift \citep{Koopmans2006, Sonnenfeld2013}, reveal dark-matter subhaloes through their effects on lensed arcs \citep{Vegetti2012}, constrain cosmology through time delays \citep{Wong2020}, and magnify distant galaxies \citep[see][for reviews]{Treu2010, Shajib2024}.
Most of these applications are limited by the number of known lenses.
Searches of ground-based imaging have found thousands of candidates \citep[e.g.,][]{Jacobs2019, Petrillo2019, Huang2020, Huang2021, Storfer2024}, while the latest generation of wide-field space-based survey telescopes is substantially increasing the number of known lenses \citep[as forecast by][]{Collett2015}.
Around 15\,000 high-confidence lens candidates have already been found in the first 2000\,deg$^2$ of \Euclid\ data \citep{ECLIPSE_A, Holloway2026b}, demonstrating the potential of wide-field space-based imaging to transform strong-lensing studies.

The \textit{Nancy Grace Roman Space Telescope} \citep{Spergel2015, Akeson2019} offers a unique view of the strong lens population.
Its Wide Field Instrument combines a 0.28\,deg$^2$ field of view with high-resolution imaging in eight filters covering 0.48--2.3\,$\umu$m \citep{Schlieder2024}.
Most of its five-year prime mission is dedicated to three Core Community Surveys: the Galactic Bulge Time-Domain Survey (GBTDS), the High-Latitude Time-Domain Survey (HLTDS), and the High-Latitude Wide-Area Survey (HLWAS; \citealt{ROTAC2025, Anbajagane2026}).
While the HLTDS is valuable for the discovery of strongly lensed transients \citep{Pierel2021}, the HLWAS is the primary survey for building large samples of galaxy-scale strong lenses.
It comprises a 2200\,deg$^2$ Wide tier in F158, an additional 2300\,deg$^2$ Medium tier in F106, F129, and F158, and a 19\,deg$^2$ Deep tier of two fields in seven filters (F087--F213), reaching 5$\sigma$ point-source depths in F158 of 26.2, 26.4, and 27.5\,AB, respectively \citep{Anbajagane2026}.
The HLWAS will provide near-infrared imaging of unmatched depth and spatial resolution over thousands of square degrees, and is therefore expected to reveal a strong lens population complementary to that of surveys such as \Euclid.

Early forecasts for \RomanT\ predict strong lens densities ranging from 5 to 95 per deg$^2$ \citep{Weiner2020, Holloway2023, Ferrami2024, Wedig2025}, with differing assumptions about galaxy populations and lens detectability, and none accounting for the final HLWAS design.
The first public \RomanT\ imaging, taken during commissioning, provides an opportunity to investigate what numbers and types of lenses are discoverable in practice.
The data span eight filters and a range of more than 3\,mag in imaging depth, with 11.3\,deg$^2$ overlapping \Euclid's first data release (DR1; \citealt{DR1-TP001}).
Here we present the first search for galaxy-scale strong lenses in \RomanT\ imaging, using a lens finder trained on \Euclid\ DR1 and adapted to \RomanT.
The range of imaging depths and wavelengths allows us to explore the dependence of lens discovery on survey design and compare the lens populations discoverable by the two telescopes.

\begin{figure*}
    \centering
    \includegraphics[width=0.95\linewidth]{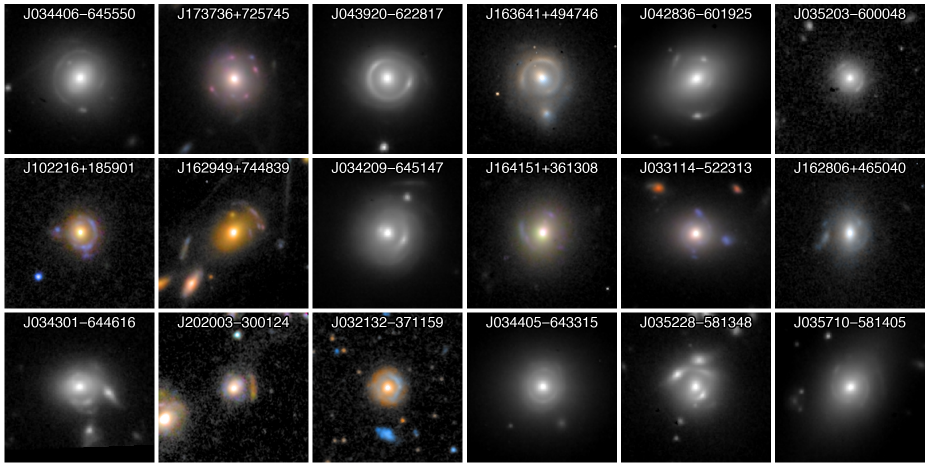}
    \caption{The 18 double-source-plane lens candidates.}
    \label{fig:dspl}
\end{figure*}

\section{Data}

\subsection{\RomanT}
\label{sec:roman}

We search the Level~3 coadds that combine the exposures of a single visit and have a pixel scale of 0.055\,arcsec\footnote{\url{https://roman-docs.stsci.edu/data-handbook/wfi-data-levels-and-products/skymap-tessellation}}, restricting our search to Galactic latitudes $|b| > 20\degr$ outside the Large Magellanic Cloud.
We search coadds with exposure times of at least 100\,s, giving 17\,960 coadds covering 31\,deg$^2$ (Table~\ref{tab:data}).
Where the longest exposure is at least 400\,s, all available filters are searched, while the remaining data are searched in a single filter to extend the search to depths shallower than the HLWAS Wide tier. Where several visits cover the same position in a given filter, we search the longest exposure.
These data were obtained during commissioning and do not represent the full science capability of \RomanT.
In particular, the data are heterogeneous in terms of both imaging depth and wavelength coverage, with most of the area searched in a single filter, 9.6\,deg$^2$ in at least two filters, and 3.7\,deg$^2$ in at least seven.
We therefore measure the depth and point spread function (PSF) directly on the coadds.
The 5$\sigma$ imaging depth is measured within an aperture with radius 0.3\,arcsec, with the noise estimated from the sky background to account for correlated noise.
On this scale, we adopt depths of 25.8, 26.0, and 27.0\,AB for the Wide, Medium, and Deep tiers of the HLWAS, respectively, based on F158 coadds with matching exposure times and accounting for the predicted 0.2\,mag shallower depth of the Wide tier due to its lower ecliptic latitude \citep{Anbajagane2026}.
The median PSF full width at half-maximum (FWHM) measured on the coadds using \textit{Gaia} stars \citep{Gaia2023} ranges from 0.15\,arcsec in F062 to 0.18\,arcsec in F213, and varies between coadds by typically 10 per cent.
The 0.11\,arcsec detector pixels undersample the PSF \citep{Hirata2024}, and the Level~3 coadds are provided on an oversampled 0.055\,arcsec grid, although many of the commissioning coadds combine only a few dithered exposures.

\begin{table}
  \centering
  \caption{Area of \RomanT\ imaging searched in each filter, in total and imaged at least as deep as the HLWAS Wide, Medium, and Deep tiers, comparing the measured 5$\sigma$ depth within an aperture of radius 0.3\,arcsec with the tier depths on this scale (25.8, 26.0, and 27.0\,AB; Section~\ref{sec:roman}).}
  \label{tab:data}
  \begin{tabular}{lrrrr}
    \hline
    Filter & \multicolumn{4}{c}{Area (deg$^2$)} \\
    \cline{2-5}
     & Total & Wide & Medium & Deep \\
    \hline
    F062 & 6.8 & 4.8 & 4.1 & 0.9 \\
    F087 & 5.6 & 3.1 & 2.4 & 0.0 \\
    F106 & 7.8 & 5.4 & 4.7 & 0.1 \\
    F129 & 7.5 & 5.4 & 4.6 & 0.1 \\
    F146 & 11.1 & 10.3 & 10.1 & 5.8 \\
    F158 & 11.9 & 7.4 & 6.2 & 0.7 \\
    F184 & 9.4 & 4.6 & 3.7 & 0.0 \\
    F213 & 7.5 & 0.2 & 0.0 & 0.0 \\
    \hline
  \end{tabular}
\end{table}

\begin{figure*}
  \includegraphics[width=0.98\textwidth]{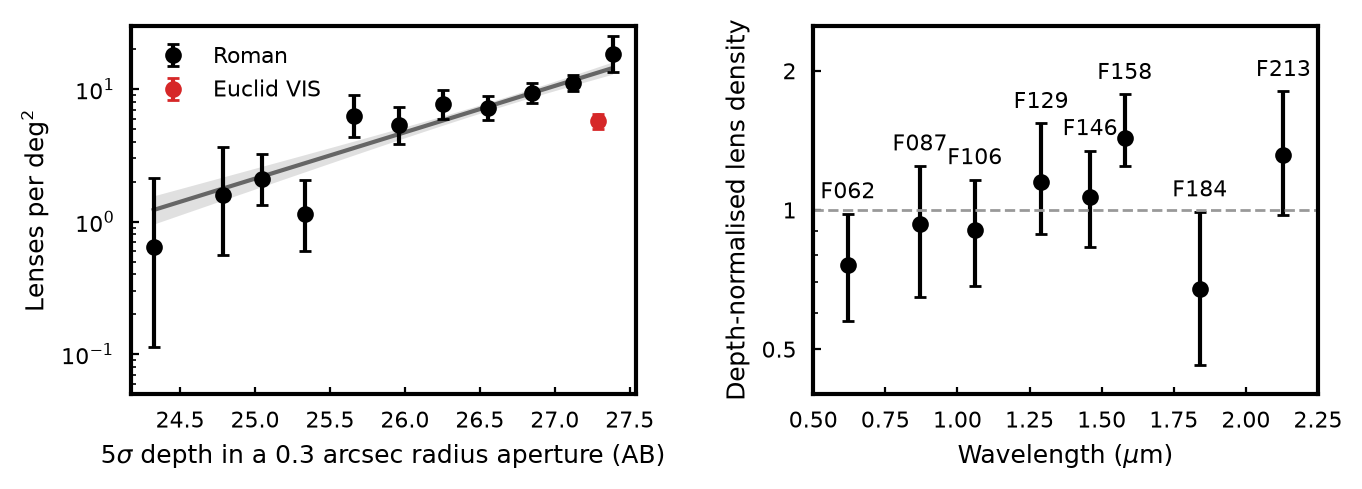}
\caption{(Left) Density of probable \RomanT\ lenses as a function of the measured depth in the deepest searched filter at each position, in bins of 0.3\,mag.
The power-law fit and its 68 per cent uncertainty (shaded) are shown, alongside \Euclid\ VIS for comparison.
(Right) Density of lenses graded probable in the single-filter images of each \RomanT\ filter at fixed depth, relative to the mean over filters (Section~\ref{sec:filter}).
Error bars are 68 per cent intervals.}
  \label{fig:depth}
\end{figure*}

\subsection{\Euclid}
\label{sec:euclid}

\Euclid\ \citep{Mellier2025} provides the most comparable wide-field space-based imaging to \RomanT, allowing us to investigate what \RomanT\ uniquely contributes to strong lens searches.
The \Euclid\ visible imager (VIS) imaging has a PSF FWHM of 0.14\,arcsec \citep{EuclidDR1VIS}, comparable to that of the \RomanT\ coadds, while its Near Infrared Spectrometer and Photometer (NISP) imaging is significantly coarser, with a PSF FWHM of around 0.35\,arcsec \citep{Jahnke2025}.
The VIS depth is comparable to that of the Wide and Medium tiers of the HLWAS, whereas NISP is about 2\,mag shallower for point sources \citep{Cropper2025, Jahnke2025, Anbajagane2026}.

The \Euclid\ filters lie within the wavelength range covered by \RomanT.
VIS broadly covers the wavelength range of F062 and F087, while the NISP $Y_\mathrm{E}$, $J_\mathrm{E}$, and $H_\mathrm{E}$ filters correspond approximately to F106, F129, and F158, respectively, and the broad F146 filter spans all three NISP bands.
\RomanT\ probes substantially deeper than \Euclid\ in the near-infrared, with approximately twice the spatial resolution.
To compare the strong lens populations discoverable by the two telescopes, we search the \Euclid\ VIS imaging across the 11.3\,deg$^2$ of overlapping coverage using the same approach as for \RomanT.
This area is predominantly covered by a single 772\,s F146 visit, which reaches a measured depth of 27.1\,AB, while the VIS imaging reaches 27.3\,AB.

\section{Lens search}
\label{sec:search}

We use a machine-learning lens finder that averages the scores of models based on the \textsc{DINOv2} \citep{Oquab2023, Vincken2026b} and \textsc{Zoobot} \citep{Walmsley2023, Walmsley2024} foundation models, trained on expert grades from the \Euclid\ DR1 lens search \citep{ECLIPSE_A, Holloway2026b}.
The training sample includes approximately 11\,000 high-confidence lens candidates from \Euclid, with all objects overlapping with the \RomanT\ imaging excluded from training.
The lens finder operates on single-filter images, and the comparable spatial resolution of \Euclid\ VIS and the \RomanT\ coadds makes it well suited to searches across all eight \RomanT\ filters.
To adapt the lens finder to \RomanT, we fine-tune it at a low learning rate on 1398 \RomanT-specific artefacts alongside a subset of the original \Euclid\ training data, which leaves its recovery of held-out \Euclid\ lenses unchanged.
We then apply the same lens finder to all \RomanT\ filters and \Euclid\ VIS.

To ensure consistent source selection between \RomanT\ and \Euclid, we adopt a common source detection procedure based on signal-to-noise rather than magnitude to account for the varying imaging depth.
We search all sources detected in each \RomanT\ coadd or \Euclid\ VIS mosaic with a signal-to-noise ratio of at least 10 within a 1\,arcsec aperture, excluding those affected substantially by imaging artefacts.
We extract 10\,arcsec cutouts at the pixel scale provided by each telescope, with noise normalisation and brightness scaling matched to the training images.
The resulting sample comprises $1.3\times10^7$ cutouts across all eight \RomanT\ filters and $3.4\times10^6$ from \Euclid.

We visually inspect all systems with a machine-learning score of at least 0.2, consisting of 1226 from \RomanT\ and 754 from \Euclid.
In a first pass, every system is classified by one expert and those classified as non-lenses are removed.
The remaining systems are then graded independently by five to seven experts as probable lenses (`more likely to be a lens than a non-lens'), possible lenses (`a lensing interpretation cannot be ruled out'), or non-lenses.
A system is classified as probable if at least half of the experts grade it as probable, and as possible if at least half grade it as at least possible.
\Euclid\ systems are graded using the VIS image alongside a VIS--NISP colour composite, reflecting the uniform multi-band coverage of the survey.
For \RomanT, where the filter coverage varies between fields, systems are graded using a colour composite of all available filters, or the single-filter image where only one is available.
To investigate the dependence of lens discovery on wavelength and depth, each \RomanT\ system is also graded separately in every filter in which it meets the score threshold, by two to four experts and without reference to its other images.
A single-filter image is classified as probable if more than half of its graders grade it as probable.

\section{Results}

We identify 197 probable and 382 possible lenses in the \RomanT\ imaging (Figs.~\ref{fig:gallery} and \ref{fig:gallery_grey}), including 138 previously unreported probable lenses.
The other 59 probable lenses, and 41 of the possible lenses, were reported in earlier searches of COSMOS \citep{Faure2008, COWLS1}, the Dark Energy Survey \citep{Nord2016, Diehl2017}, the DESI Legacy Imaging Surveys \citep{Stein2022, Storfer2024, Inchausti2026}, UNIONS \citep{Storfer2026}, and \Euclid\ \citep{Walmsley2025, ECLIPSE_A, Li2026, Vincken2026b, Xu2026}.

Although grades are known to vary between individuals \citep{Rojas2023}, ours correlate closely with those of the \Euclid\ DR1 search \citep{ECLIPSE_A}.
Of the 54 DR1 grade A lenses in the area searched, we classify 45 as probable and four as possible, while of the 72 grade B lenses, we classify 14 as probable and 20 as possible.
Our grading is therefore conservative, targeting the most probable candidates on which our analysis of trends is based, with our probable class broadly corresponding to grade A.
Our search remains incomplete, with many more lens candidates likely to be recovered through deeper visual inspection and the use of a lens finder trained more specifically for \RomanT\ imaging.
However, even a more complete search of the commissioning data would not provide a perfectly representative sample of the lenses discoverable in the planned surveys given the differences in instrument performance and survey design.
The sample presented here nevertheless provides a first view of the strong lenses discoverable with \RomanT, while the consistent selection of probable lenses allows us to begin exploring how lens discovery depends on survey properties.

Among our candidates are 18 potential double-source-plane lenses that were flagged by the inspectors (Fig.~\ref{fig:dspl}).
Such systems are rare but valuable, as their two Einstein radii tightly constrain the mass distribution of the deflector \citep{Gavazzi2008, Sonnenfeld2012}, and their ratio constrains cosmology independently of the Hubble constant \citep{Collett2014, Bowden2025}.
Some of these candidates could plausibly be examples of strong lensing by spiral galaxies, where the spiral arms can mimic a second set of lensed images (e.g., J043920$-$622817; see Fig.~\ref{fig:spiral} for lens model).

\subsection{Lens density and depth}
\label{sec:depth}

The commissioning data span more than 3\,mag in imaging depth, allowing us to investigate how lens density scales with depth.
We fit a power law to the density of probable lenses as a function of the measured depth in the deepest filter for each lens.
We find that the lens density increases by a factor of $2.2\pm0.2$ per magnitude of imaging depth (Fig.~\ref{fig:depth}).
At the depths of the Wide, Medium, and Deep tiers, this corresponds to $4.0\pm0.4$, $4.7\pm0.5$, and $10.2\pm0.8$ probable lenses per deg$^2$, respectively.
Including the possible lenses increases these densities around three-fold.
The 7.0\,deg$^2$ that reaches or exceeds the Deep tier depth contains $12.0\pm1.3$ probable lenses per deg$^2$, or $10.4\pm1.3$ per deg$^2$ across the 6.4\,deg$^2$ outside the cluster fields around Fornax~A and Abell~3128 where the intrinsic lens density is expected to be higher.
Notably, most of the area is searched in a single filter, including 5.2 of the 7.0\,deg$^2$ that reach the Deep tier depth, whereas the HLWAS Medium and Deep tiers will be imaged in three and seven filters, respectively.
While the absolute lens densities may evolve with future searches, the measured trend indicates how strong lens discovery will scale across the HLWAS tiers.

\begin{figure}
  \includegraphics[width=\columnwidth]{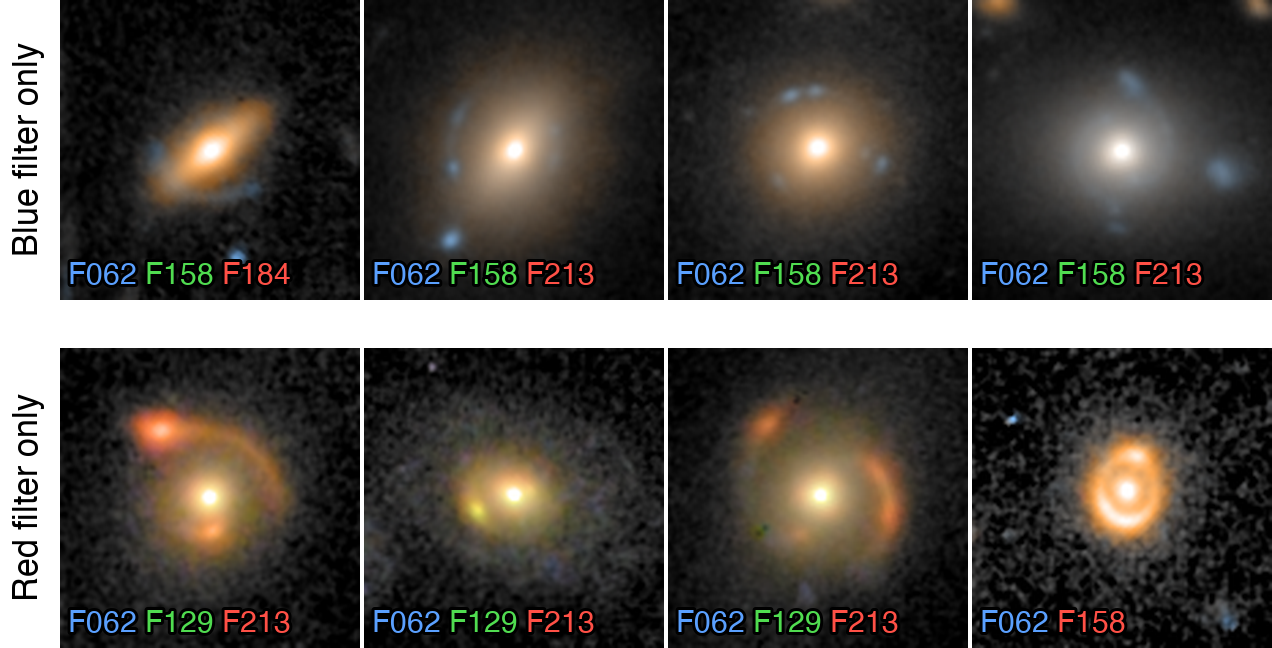}
  \caption{Probable lenses that the network finds only in a blue filter (F062, top) or only in a red filter (F158 or F184, bottom). Stamps are 6\,arcsec across.}
  \label{fig:filter}
\end{figure}

\begin{figure*}
  \centering
  \includegraphics[width=0.95\textwidth]{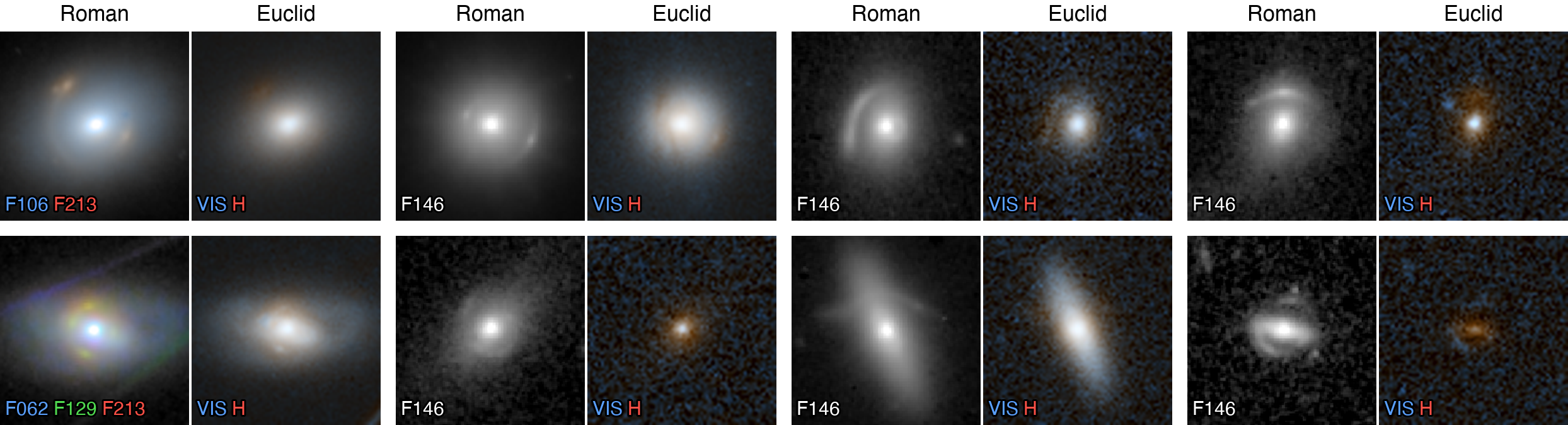}
  \caption{Lenses found in \RomanT\ that are not candidates in \Euclid, shown in \RomanT\ (in colour where several filters have data) and in \Euclid\ VIS and NISP colour. Stamps are 6\,arcsec across.}
  \label{fig:overlap}
\end{figure*}

\subsection{Wavelength and colour}
\label{sec:filter}

Using our derived density--depth relation, we compare the lens densities recovered in each filter at fixed imaging depth, accounting for differences in lens density between observing programmes.
We find no significant differences between filters, with the inferred lens densities all within a factor of about 1.5 of the mean (Fig.~\ref{fig:depth}, right).
While the lens densities are comparable, searches at different wavelengths recover complementary lens populations.
Of the 49 probable lenses imaged to comparable depths (within 0.5\,mag) in both a blue filter (F062 or F087) and a red filter (F158 or F184), 26 are recovered in both the blue and red filters, five only in the blue filter, and 18 only in the red filter.
The lens finder therefore selects these systems in only one of the two wavelength ranges in 47 per cent of cases, compared to 17 per cent for neighbouring near-infrared filters at matched depths.
Examples of lenses recovered exclusively at shorter or longer wavelengths are shown in Fig.~\ref{fig:filter}.
The bluer filters appear to favour lenses with the blue star-forming sources typical of optical lens samples, whereas the redder filters reveal lenses with redder background sources whose lensing features are less apparent at optical wavelengths.

In addition to the choice of filter, the availability of colour information has a substantial impact on lens identification.
Of the 606 objects imaged in multiple filters, 67 are classified as probable lenses in colour, compared to 48 in their best single filter, an increase of $40\pm13$ per cent\footnote{For consistency, we include only grades from inspectors who assessed both the single-filter and colour images of each system}.
Almost all of the additional probable lenses are classified as possible lenses in their best single filter, suggesting that colour information primarily increases confidence in already identifiable lensing features rather than revealing previously unrecognised systems.
Colour also resolves ambiguity in the other direction, with 127 of the 219 systems classified as possible in their best single filter graded as non-lenses in colour.

Both wavelength coverage and colour information are particularly relevant to the HLWAS, with the Wide tier imaging in a single near-infrared filter (F158) and the Medium tier in three near-infrared filters (F106, F129, and F158).
While the Medium tier benefits from colour information, neither tier includes optical imaging, potentially limiting the recovery of lenses preferentially identified at shorter wavelengths.
However, 2087\,deg$^2$ of the Medium tier and 368\,deg$^2$ of the Wide tier overlap the \Euclid\ Wide Survey \citep{Anbajagane2026}, where VIS provides optical imaging at comparable spatial resolution.
The broader wavelength coverage of the seven-filter Deep tier should also help recover a more diverse lens population.

\subsection{Complementarity of \RomanT\ and \Euclid}
\label{sec:overlap}

Across the 11.3\,deg$^2$ of overlapping imaging, we identify 96 probable lenses with \RomanT\ and 65 with \Euclid, corresponding to a factor of $1.5\pm0.2$ more probable lenses.
As the \RomanT\ imaging of this area is slightly shallower than VIS (Section~\ref{sec:euclid}), the higher lens density recovered with \RomanT\ cannot be attributed to deeper imaging.
Moreover, the search itself may favour \Euclid, as the lens finder is primarily trained on \Euclid\ images and colour information is always available when grading the \Euclid\ systems, unlike for the single-filter \RomanT\ imaging.

Of the 65 \Euclid\ probable lenses, 43 are classified as probable or possible lenses in \RomanT, with the majority of the missed systems (16 of 22) lying where the \RomanT\ imaging is more than 0.5\,mag shallower than VIS.
The remaining six lie where the imaging reaches comparable depths but only the near-infrared F146 filter is available, in which the lensed arcs are not readily apparent.
Conversely, 35 of the 96 \RomanT\ probable lenses are not identified as lens candidates in \Euclid, some of which are shown in Fig.~\ref{fig:overlap}.
None of these lies where the \RomanT\ imaging is substantially deeper than VIS: 25 lie where the imaging depths are comparable and ten where the \RomanT\ imaging is shallower.
Although we do not search the NISP imaging directly, inspection of these systems in NISP shows that their lensing features are not readily recognisable, owing to its shallower depth and lower spatial resolution.
These systems demonstrate the value of \RomanT's combination of near-infrared sensitivity and high spatial resolution for strong lens discovery in this regime.

\subsection{Properties of the lens population}
\label{sec:models}

To investigate the properties of the lens population identified by \RomanT, we model the 176 galaxy--galaxy probable lenses (excluding 21 group/cluster-scale systems) with \textsc{PyAutoLens} \citep{Nightingale2021}\footnote{\url{https://github.com/PyAutoLabs/PyAutoLens}}, following the parametric stage of the \Euclid\ DR1 modelling pipeline \citep{Nightingale2026c}.
The lens mass is parametrised as a singular isothermal ellipsoid \citep{isothermalellipse} with external shear, the lens light as a multi-Gaussian expansion \citep{Cappellari2002, He2024}, and the source light as a S\'ersic profile \citep{Sersic1968}.
We obtain reliable models for 126 of the 176 systems, with modelling failures typically arising from complex lens light morphologies or contamination from neighbouring objects.
Further details of the modelling procedure and examples of successful models are provided in Appendix~\ref{app:models}.
For the 26 systems also successfully modelled in \Euclid\ DR1, the inferred Einstein radii agree well, with a median difference of $-0.7$\,per cent and a scatter of 4.6\,per cent.

\begin{figure}
    \centering
    \includegraphics[width=0.8\linewidth]{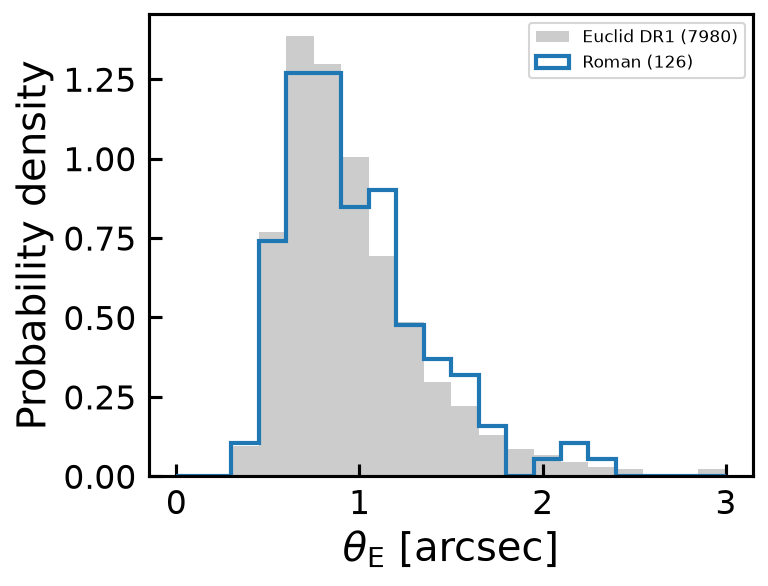}
    \caption{Einstein radius distributions of the 126 successfully modelled probable lenses identified in \RomanT\ imaging and the 7980 successfully modelled high-confidence lens candidates from \Euclid\ DR1.}
    \label{fig:theta_e}
\end{figure}

Given the higher spatial resolution of \RomanT\ in the near-infrared, we investigate whether our search recovers lenses with smaller Einstein radii than those in the \Euclid\ DR1 sample.
The Einstein radius distribution of the 126 successful models is similar to that of the 7980 successfully modelled high-confidence \Euclid\ DR1 lenses \citep{Nightingale2026c}, with median Einstein radii of 0.89 and 0.87\,arcsec, respectively (Fig.~\ref{fig:theta_e}).
Among the successfully modelled systems, we therefore find no evidence that this \RomanT\ search extends the lens population towards smaller Einstein radii, although notably neither search uses lens-light-subtracted images, in which such systems would be more easily identified \citep{Collett2015}.
Furthermore, the nature of the commissioning data means that we would expect the planned surveys to have more stable and better-sampled imaging, which should allow compact systems to be better resolved.

These lens models enable us to study the deflectors and sources separately, using forced photometry on the VIS imaging to measure the colours of both components.
Among the systems modelled in F146 in the area overlapping with \Euclid, the sources of the 11 lenses identified only by \RomanT\ are redder than those of the 24 also identified by \Euclid, with a median pairwise difference in VIS$-$F146 colour of $0.72^{+0.35}_{-0.20}$\,mag.
The deflectors are redder by $0.25^{+0.29}_{-0.21}$\,mag in the same colour, consistent with no difference, and we find no significant differences in source-to-deflector flux ratio in F146 or Einstein radius.
These results suggest that the complementary lens population recovered by \RomanT\ is primarily distinguished by the colours of the lensed sources.
This is consistent with \citet{Holloway2023}, whose predictions suggest that lensed sources detectable in near-infrared imaging but not in VIS should be redder by around 0.9\,mag in VIS$-Y_\mathrm{E}$, and are typically dustier, with older stellar populations, rather than at higher redshift.


\section{Discussion and conclusions}
\label{sec:discussion}

This search of the \RomanT\ commissioning data demonstrates the importance of imaging depth, wavelength coverage, and colour information for strong lens discovery.
The density of probable lenses increases by a factor of $2.2\pm0.2$ per magnitude of imaging depth, while searches in the different \RomanT\ filters recover similar lens densities but complementary lens populations.
The availability of colour information further increases the number of probable lenses by approximately 40 per cent, showing the value of multi-filter imaging for strong lens searches.

These measurements provide an empirical basis for forecasting the number of lenses discoverable in the HLWAS.
For the Wide and Medium tiers, we estimate lens densities using imaging that matches their planned filter coverage and reaches within 0.5\,mag of their respective depths.
For the Wide tier, we recover $4.5^{+1.1}_{-0.9}$ probable lenses per deg$^2$ in F158 alone, corresponding to $9800^{+2500}_{-2000}$ across 2200\,deg$^2$.
For the Medium tier, $5.3^{+1.6}_{-1.2}$ lenses per deg$^2$ are classified as probable in at least one of its three filters, corresponding to $17\,000^{+5000}_{-4000}$ across 2300\,deg$^2$ after accounting for the gain from colour information.
For the 19\,deg$^2$ Deep tier, the density of $10.4\pm1.3$ probable lenses per deg$^2$ measured outside the cluster fields implies $197\pm24$ lenses, likely an underestimate given the broader wavelength coverage of the planned survey.
Including possible lenses increases the forecast numbers to around 28\,000 and 35\,000 for the Wide and Medium tiers, respectively.

These forecasts reflect the population recoverable with the present search method rather than the full population of detectable lenses, and do not account for incompleteness.
Forecasts based on the probable lenses are therefore effectively lower limits, with uncertainties that are statistical only.
Our classifications are based on a relatively small number of experts (between five and seven) using a qualitative grading scheme, and grades are known to vary between individuals \citep{Rojas2023}.
While different grading teams and classification schemes would give different absolute lens numbers, we expect the relative trends with depth, wavelength, and colour to be less sensitive to these choices.
Lens finders trained specifically on \RomanT\ imaging, searches that exploit multiple filters simultaneously, and injection tests to quantify completeness will allow the strong lens population to be characterised more fully.
While this search uses imaging alone, \RomanT\ will also provide slitless spectroscopy over much of the HLWAS \citep{Anbajagane2026}, which will likely enable spectroscopic confirmation and redshift measurements for a subset of the lens population.

Although the smaller area of the HLWAS means that \RomanT\ is unlikely to discover as many strong lenses as the \Euclid\ Wide Survey, its scientific value lies in the complementary population it probes.
Across the area of overlapping coverage, our search of predominantly single-filter \RomanT\ imaging identifies $1.5\pm0.2$ times as many probable lenses as \Euclid, with approximately a third of the \RomanT\ probable lenses not identified as lens candidates in \Euclid.
These additional lenses have similar measured Einstein radii and deflector colours, but their lensed sources are approximately 0.7\,mag redder in VIS$-$F146 than those of lenses identified by both telescopes.
We also identify double-source-plane lens candidates at a substantially higher density than \Euclid\ DR1 (0.6 and 0.04 per deg$^2$, respectively; \citealt{TianDSPLeclipse}).
We note that these systems have not been confirmed and the comparison does not account for differences in imaging depth or candidate selection; nevertheless, the high density of candidates suggests that the broad wavelength coverage and near-infrared sensitivity of \RomanT\ may be particularly valuable for identifying systems with multiple sources at different redshifts.
These results demonstrate the potential of \RomanT\ to build large and diverse samples of strong gravitational lenses, opening up statistical studies of lensed galaxies across a broader range of source populations.

\section*{Acknowledgements}
The author thanks T. Collett, P. Holloway, W. Enzi, D. Ballard, T. Li, C. Storfer, and C. Krawczyk for their contributions to the visual grading of the lens candidates and for valuable discussions and comments on the work.
This work is supported through a graduate studentship from the UKRI STFC and the University of Portsmouth.
This work has received funding from the European Research Council (ERC) under the European Union's Horizon 2020 research and innovation programme (LensEra: grant agreement No. 945536).
Numerical computations were carried out on the SCIAMA High Performance Compute (HPC) cluster, which is supported by the ICG and the University of Portsmouth.
This work is based on observations made with the NASA Nancy Grace Roman Space Telescope. Roman is supported by NASA's Science Mission Directorate. The data were obtained from the Mikulski Archive for Space Telescopes at the Space Telescope Science Institute, which is operated by the Association of Universities for Research in Astronomy, Inc., under NASA contract NAS5-26555 for Roman. These observations are associated with the Commissioning Program, Program IDs 1009, 1020, 1022, 1023, 1024, 1028, 1033, 1040, 1047, 1049, 1055, 1060, 1061, 1062, 1083, 1084, 1088, 1089, 1093, and 1096.
This work has made use of the Euclid Data Release 1 (DR1) from the European Space Agency (ESA) mission Euclid, available at \url{https://www.cosmos.esa.int/web/euclid/data-release-dr1}.
AI was used in writing the code used for the analysis and the production of figures, and to suggest and refine wording throughout the manuscript for conciseness and clarity.

\section*{Data Availability}
The catalogue of the 197 probable and 382 possible lenses, with their positions, grades, network scores, filter information, and prior publications, is available on Zenodo together with images (\url{https://doi.org/10.5281/zenodo.25235257}).
The \RomanT\ data are publicly available from the Mikulski Archive for Space Telescopes (MAST), and the \Euclid\ DR1 data \citep{EuclidDR1} at \url{https://www.cosmos.esa.int/web/euclid/data-release-dr1}.
The lens finder is built on the publicly available \textsc{DINOv2}\footnote{\url{https://github.com/facebookresearch/dinov2}} and \textsc{Zoobot}\footnote{\url{https://github.com/mwalmsley/zoobot}} foundation models, fine-tuned on the labels from the \Euclid\ DR1 lens search (\url{https://doi.org/10.5281/zenodo.19654904}).

\bibliographystyle{mnras}
\bibliography{refs}

\onecolumn

\appendix

\section{Lens modelling}
\label{app:models}

\begin{figure*}
    \centering
    \includegraphics[width=0.87\textwidth]{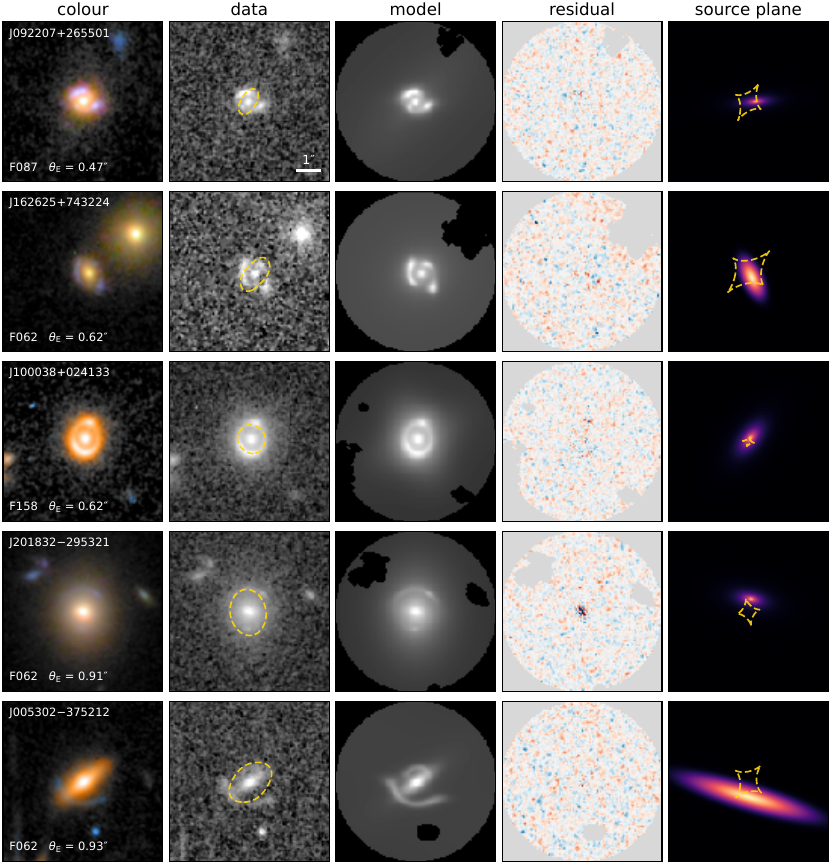}
    \caption{Examples of successful lens models: the \RomanT\ colour image, the data in the modelled filter with the critical curve, the model, the normalised residuals ($-3$ to $3\sigma$), and the reconstructed source with the caustic.
    Image panels are 7\,arcsec and source-plane panels 1.8\,arcsec across.}
    \label{fig:models}
\end{figure*}

We model each system using the noise map of the \RomanT\ coadd and a PSF constructed from \textit{Gaia} stars in the same image, or a Moffat profile of the median width for that filter where too few stars are available. Model parameters are inferred using the nested sampler \textsc{nautilus} \citep{Lange2023}.
Each system is modelled in the \RomanT\ filter in which it receives the highest lens finder score.
We adopt a circular mask of radius 3.5\,arcsec, masking neighbouring sources where necessary.
For systems where the default modelling procedure fails, we adjust the masks, light profiles, or model constraints as required.

We assess the reliability of each model using a series of diagnostic checks, flagging systems with:
\begin{itemize}
    \item sampling convergence issues;
    \item reduced $\chi^2 > 1.5$;
    \item Einstein radii or source sizes reaching the edges of their priors;
    \item offsets between the mass and light centres exceeding 0.2\,arcsec;
    \item source positions outside the Einstein radius;
    \item external shear exceeding 0.25.
\end{itemize}

\begin{figure*}
    \centering
    \includegraphics[width=0.9\textwidth]{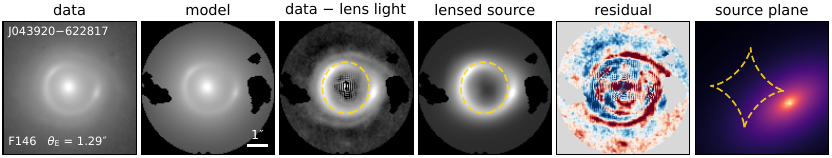}
    \caption{Lens model of J043920$-$622817 in F146: the data, the model, the data with the lens light model subtracted and the lensed source model (both with the critical curve), the normalised residuals ($-3$ to $3\sigma$), and the reconstructed source with the caustic.
    Image panels are 7\,arcsec and the source-plane panel 0.4\,arcsec across.}
    \label{fig:spiral}
\end{figure*}

We visually inspect all models, using these diagnostics to identify potential modelling failures.
Examples of successful lens models are shown in Fig.~\ref{fig:models}.
Figure~\ref{fig:spiral} shows a model of the system J043920$-$622817, using a multi-Gaussian expansion for the lens light and a single S\'ersic source. Residuals trace structure that is likely explained either by spiral arms of the lensing galaxy or by a second lensed source.

\bsp
\label{lastpage}
\end{document}